\documentclass[letter]{aa}  

\usepackage[dvipsnames]{xcolor}

\usepackage[]{hyperref}
\usepackage{graphicx}	
\usepackage{txfonts}
\usepackage{booktabs}
\usepackage{amsmath}	
\usepackage{color}
\usepackage{soul}
\usepackage{multirow}
\usepackage{float}
\restylefloat{table}
\usepackage{placeins}

\newcommand{\ms}{\,M_{\odot}}
\newcommand{\rs}{\,R_{\odot}}
\newcommand{\mbh}{M_{\rm BH}}
\newcommand{\mwd}{M_{\rm WD}}

\newcommand{\ac}{\alpha_{\rm CE}}
\newcommand{\g}{\textit{Gaia} BH21}
\newcommand{\dd}{\,\mathrm{d}}

\begin{document} 

 \title{Forming \textit{Gaia} BH21 through isolated binary evolution}
 \titlerunning{Forming \textit{Gaia} BH21 through isolated binary evolution}

   \author{A. Santos-García\inst{1}\fnmsep\thanks{E-mail: alejandro.santos.garcia@upc.edu},
          S. Torres\inst{1,2},
          A. Rebassa-Mansergas\inst{1,2},
          R. Raddi\inst{1},
          L. G. Althaus\inst{1}
          }

   \institute{Departament de F\'{\i}sica, Universitat Polit\`{e}cnica de Catalunya, c/ Esteve Terradas 5, 08860 Castelldefels, Spain        
         \and
             Institut d'Estudis Espacials de Catalunya, Esteve Terradas, 1, Edifici RDIT, Campus PMT-UPC, 08860 Castelldefels, Barcelona, Spain }

   \date{Received XXX / Accepted XXX}
\authorrunning{Santos-García et al.}

  \abstract
   {\textit{Gaia} DR4 has revealed more than twenty new dormant black holes (BHs) in binaries. At $\sim$200\,pc, \textit{Gaia} BH21 is among the nearest and one of only two known BHs with a white dwarf (WD) companion. Its nearly circular 173-day orbit is far smaller than the radius the BH progenitor would have reached, and the low WD mass implies envelope loss before helium ignition.}
   {We investigate whether isolated binary evolution can reproduce the component masses and orbital period of \g, and what the WD mass reveals about its progenitors.}
   {We used the binary population synthesis code \texttt{MRBIN} to evolve 2\,602\,800 distinct initial binaries across three targeted grids spanning metallicities from $Z=0.002$ to $0.030$. We selected one of the models reproducing the observed properties of \g\ and followed its detailed evolution to illustrate the two successive episodes of mass transfer.}
   {Of the 99\,970 bound BH + helium-core WD binaries in our grids, 23 reproduce both component masses and the orbital period of \g. Their progenitors have initial masses of $26.0$--$27.7\ms$ and $0.85$--$1.15\ms$, metallicities $Z=0.002$--$0.0095$, and they produce WDs of $0.385$--$0.399\ms$. In all of them, a common-envelope phase leaves the BH with a main-sequence companion in an orbit of 9--32 days, which stable mass transfer from the companion on the red giant branch later widens to the observed period.}
{Isolated binary evolution can account for the long orbital period of \g\ despite substantial orbital contraction during the first interaction. The WD mass traces the progenitor metallicity: the measured value favours a near-solar-metallicity donor, whereas our wind prescriptions form a $\sim 10\,\ms$\ BH only at subsolar metallicity. A more precise WD mass would test this formation scenario and constrain the winds of the BH progenitor.}

 \keywords{binaries: general -- stars: black holes -- white dwarfs -- stars: evolution -- stars: individual: \textit{Gaia} BH21}
\maketitle
\nolinenumbers

%



\section{Introduction}

Astrometric observations of detached binaries can reveal dormant stellar-mass black holes (BHs) through the orbital motion of their luminous companions. Before \textit{Gaia} Data Release 4 (DR4), three such systems were known: \textit{Gaia} BH1 and BH2, which host a Sun-like star and a red giant, respectively \citep{bh1,chakrabarti2023,bh2,tanikawa2023}, and \textit{Gaia} BH3, a $\sim33\ms$ BH orbited by a metal-poor giant \citep{bh3}. All three companions move in wide, highly eccentric orbits with au-scale separations. In particular, the separations of BH1 and BH2 pose a challenge to isolated binary evolution: they are too wide to be the outcome of a common envelope, yet too small for a low-mass companion to have avoided the expanding progenitor of the BH. Modified isolated-binary prescriptions, formation in hierarchical triples, and dynamical interactions in stellar clusters have all been proposed to explain them \citep{kotko,li2024,dicarlo,nagarajan2025}.

The recent discovery of \g\ \citep[\textit{Gaia} DR4~4967649197068254080;][]{gaia} adds a further constraint on the formation of dormant BH binaries. Its visible companion is itself a stellar remnant, a low-mass white dwarf (WD), and its astrometric orbit is nearly circular, with a period $P=172.78\pm0.13\dd$ and an eccentricity $e=0.03\pm0.02$. From a fit to the spectral energy distribution of the WD, \citet[][their Table~1]{gaia} derived $\mwd=0.37\pm0.03\ms$ and inferred $\mbh=10.24^{+0.79}_{-0.73}\ms$. From the WD effective temperature and radius, \citet{elbadry2026} independently obtained $\mwd=0.35\pm0.02\ms$ using He-core WD cooling models \citep{althaus2013}; the same work reports a second BH with a WD companion, \textit{Gaia} BH27, whose massive, magnetic WD points instead to a merger origin. The orbit of BH21 implies a relative semimajor axis of about $1.33$~au ($\approx290\,R_\odot$), much smaller than the radius that the BH progenitor would have reached as a red supergiant.

The low WD mass implies that its progenitor lost its envelope on the red giant branch (RGB), before helium ignition, presumably stripped by the BH. \citet{elbadry2026} noted that this mass is roughly what is expected for stable mass transfer from a red giant at the observed period \citep{rappaport}. In this scenario, the orbit widened considerably as the giant transferred its envelope to the much more massive BH, so the binary must have been substantially tighter immediately after BH formation than it is today.

The WD mass provides a way to test this interpretation. For a low-mass red giant with a degenerate helium core, the stellar radius depends strongly on the core mass. As long as the giant fills its Roche lobe, its radius also constrains the orbital separation. When the envelope is stripped and the donor contracts, the remaining core mass and the orbital period are therefore closely related. This relation has long been used to interpret the properties of helium-core white dwarfs (hereafter He WDs) orbiting millisecond pulsars \citep{rappaport, tauris1999}.

The goal of this Letter is to test whether isolated binary evolution can lead to the formation of \g. We follow both stars from the zero-age main sequence through two episodes of mass transfer, a common envelope followed by stable mass transfer onto the BH, and compare the outcomes of a large grid of initial binaries with the orbital and physical parameters of the system. We then use the measured orbital period to constrain the WD mass and, through it, the metallicity of the progenitors, and examine the implications for the age of \g.

\vspace{-0.25cm}

\section{Methods}

We call the initially more massive star (the BH progenitor) the primary (star~1) and its companion (the WD progenitor) the secondary (star~2), irrespective of their later evolution. To form \g, the secondary must survive the primary's envelope ejection in an orbit tight enough to fill its Roche lobe on the RGB; if contact occurs too early, it leaves a lighter WD in a shorter orbit. The post-common-envelope separation must therefore fall within a narrow range.

\subsection{Search for progenitors}

We evolved coeval binaries from the zero-age main sequence with the binary population synthesis code \texttt{MRBIN} \citep{santos,santos26}, which incorporates the rapid stellar and binary evolution algorithms of \citet{hurley00,hurley02}, with improvements implemented by our group \citep{camacho14,cojocaru17,canals18}, and which we previously used to reconstruct the progenitors of observed post-common-envelope binaries \citep{torres2025}.

We evolved 2\,602\,800 distinct initial binaries in three grids (Appendix~\ref{app:grids}): an initial exploration with $M_{1,\rm i}=24$--$29\ms$, $M_{2,\rm i}=0.85$--$1.30\ms$, and $Z=0.002$--0.03; an extension of the primary mass to $60\ms$ at the five highest metallicities; and a finer grid at $Z=0.008$--0.012. Initial eccentricities range from 0 to 0.9, and initial periods were sampled so that $P_{\rm i}(1-e_{\rm i})^{3/2}=650$--4300~d.

\subsection{Envelope ejection and mass transfer}

We followed the standard treatment of binary interactions in \citet{hurley02}, as implemented in \texttt{MRBIN} \citep[see][and references therein]{santos,santos26}; details are given in Appendix~\ref{app:setup}. Common-envelope (CE) evolution uses the energy formalism \citep{webbink,ivanova} with $\ac=0.3$ and a binding-energy parameter that includes half of the ionisation energy \citep{claeys}. We included tidal interactions and orbital angular momentum losses through stellar winds and gravitational-wave emission, and limited accretion onto the BH to the Eddington rate. Although substantial natal kicks have been inferred for some BHs in X-ray binaries \citep{repetto17,atri19}, we adopted a zero natal kick as a limiting case consistent with BH formation through direct collapse.

\section{Results}

\subsection{The progenitors of \textit{Gaia} BH21}

\begin{figure}
\centering
\includegraphics[width=0.95\columnwidth]{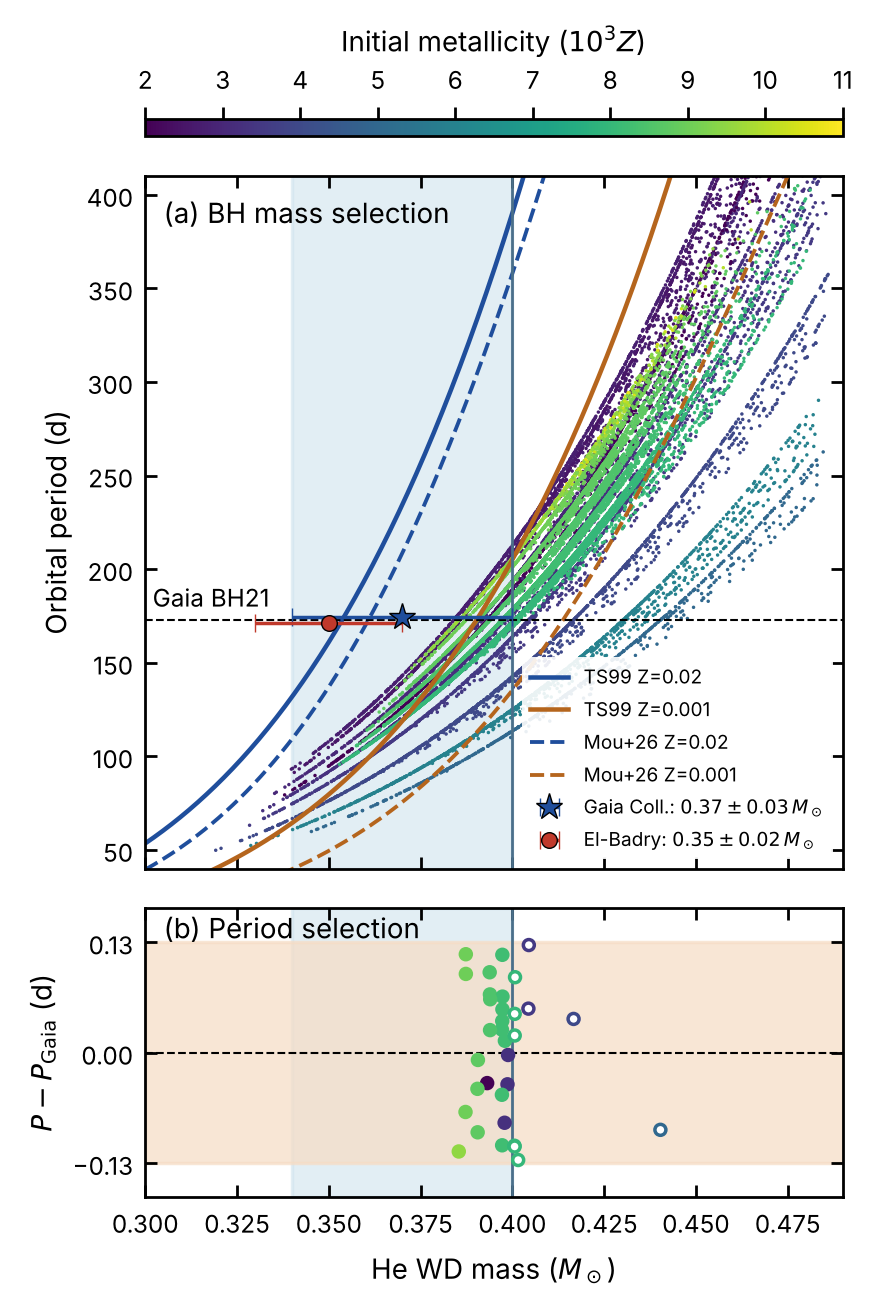}
\caption{Comparison between simulated and observed parameters. (a) Final orbital period versus He WD mass for binaries within the adopted BH mass interval, coloured by initial metallicity. Solid and dashed lines show the core-mass--period relations of \citet{tauris1999} and \citet{mou2025} for $Z=0.02$ (blue) and $Z=0.001$ (brown). The blue star and band mark the WD mass of \g\ and its $1\sigma$ interval from \citet{gaia}, used for selection; the red circle marks the value of \citet{elbadry2026}. The dashed horizontal line marks the observed period. (b) Period residuals for the 33 systems in the observed interval (orange band). The 23 filled circles also satisfy the WD mass cut (blue band).}
\label{fig:grid}
\end{figure}

We evolved all binaries for 13~Gyr and selected bound BH plus He-WD systems whose BH mass, WD mass, and orbital period lie within the $1\sigma$ intervals of \citet{gaia}. For the WD, we adopted their interval, $\mwd=0.34$--$0.40\ms$, which encompasses the value of \citet{elbadry2026}; we discuss the difference between the two estimates in Sect.~\ref{sec:discussion}. Among 2\,602\,800 distinct initial binaries, 99\,970 formed bound BH plus He-WD systems. Of these, 21\,440 have $\mbh=9.51$--$11.03\ms$. Requiring that the final orbital period is $P=172.78\pm0.13$\,d reduces the sample to 33 systems, of which 23 also satisfy the WD mass constraint (Fig.~\ref{fig:grid}). Their initial and final parameters and total ages are given in Table~\ref{tab:grid}.

All 23 systems have circular orbits, which are consistent with the measured eccentricity at $1.5\sigma$. Adopting the measured parallax of $5.019$~mas and assuming negligible optical emission from the BH, we obtain angular semimajor axes ranging from 6.29 to 6.63~mas for these 23 models, compared with the observed $6.461\pm0.092$~mas \citep{gaia}.

The measured orbital period strongly constrains the lower limit on the WD mass in our models (Fig.~\ref{fig:grid}). Among the 33 models satisfying the BH mass and period cuts, the lightest WD has $0.385\ms$, within the interval of \citet{gaia} but $\simeq$1.8$\sigma$ above the value of \citet{elbadry2026}; models with $\mwd=0.34$--$0.37\ms$ reach periods of at most 143~d. This follows from the core-mass--period relation: giants with more massive cores are larger and detach at wider separations \citep{rappaport}. The relation also depends on metallicity, metal-poor donors leaving more massive WDs at a given period \citep{tauris1999,mou2025}. Our models, however, lie close to the low-metallicity ($Z=0.001$) relations at all metallicities (Fig.~\ref{fig:grid}). At $Z\simeq0.009$, they give $\mwd\simeq0.387\ms$ at the observed period, whereas interpolating the detailed relations yields 0.36--$0.375\ms$. The value of \citet{elbadry2026} lies on the near-solar relations. The solutions cluster at $M_{1,\rm i}=26.0$--$27.7\ms$ and $M_{2,\rm i}=0.85$--$1.15\ms$ (Fig.~\ref{fig:density}), implying extreme initial mass ratios $q_{\rm i}\simeq0.03$--0.04; no primary above $29\ms$ produced a BH in the required mass range (Sect.~\ref{sec:metal}).

\subsection{The primary star evolution}

All 23 solutions (Table~\ref{tab:grid}) follow the same formation channel: a CE phase followed by stable mass transfer from the secondary onto the BH. We illustrate it with Model~1 (Fig.~\ref{fig:evolution}), which starts with a $26\ms$ primary and a $0.85\ms$ secondary in an eccentric orbit ($e_{\rm i}=0.4$) with a period of 19.8~yr and an initial semimajor axis of 21.91~au.

Stellar winds widen the orbit from 4\,711 to $6\,132\rs$ by the early asymptotic giant branch (EAGB) phase. As the primary expands into a supergiant, tides contract and partially circularise the orbit. At 8.362~Myr the $19.47\ms$ primary fills its Roche lobe at an orbital separation of $a=3974\rs$ ($18.48$\,au) and $e=0.125$. The donor-to-accretor mass ratio is 22.8. After the CE, the system consists of a $9.735\ms$ BH and a $0.853\ms$ main-sequence companion in a circular orbit with $a=92.96\rs$ and $P=31.92\dd$. This contraction is consistent with unstable mass transfer and CE ejection.  The code records CE ejection and BH formation at the same evolutionary time, so the interval between the two events is not resolved; we assume that the mass loss at collapse is instantaneous and that the BH receives no natal kick. At the onset of the CE phase, the primary has a core mass of $10.11\,M_\odot$, which becomes the stripped star upon envelope ejection. The resulting BH retains approximately 96\% of this mass. Such a small mass loss, together with our assumption of a negligible natal kick, is consistent with the collapse scenario inferred for the BH binary VFTS~243 \citep{vigna2024}. Similarly, \citet{burdge2024} inferred a natal kick of $\lesssim5\,\mathrm{km\,s^{-1}}$ for the BH in V404~Cygni from the survival of its wide tertiary companion.

\subsection{The secondary star evolution}

At 12.557~Gyr the $0.838\ms$ secondary fills its Roche lobe on the RGB with a $0.286\ms$ helium core. The donor-to-accretor mass ratio is now 0.086, so mass transfer is stable and the binary would have appeared as a low-mass X-ray binary. Over 30.46~Myr the donor loses $0.444\ms$ and the BH gains $0.443\ms$. The orbit widens from 92 to $288\rs$ as the donor becomes a detached He-WD (Fig.~\ref{fig:transfer}). 

For a circular binary, the final orbital angular momentum is $ J_{\rm orb}\propto M_1M_2[a/(M_1+M_2)]^{1/2}$. During the second mass-transfer episode, the orbital angular momentum decreases from $1.46\times10^{46}$ to $1.27\times10^{46}\,\mathrm{kg\,m^2\,s^{-1}}$, corresponding to a reduction of approximately 13\%, mainly through wind mass loss. However, the product of the stellar masses nearly halves, allowing the orbit to expand despite this loss of angular momentum.

As a test, we repeated the calculations for Models 1--4 without including the contribution of ionisation energy to envelope ejection and obtained  shorter final orbital periods in all four cases.
The tighter post-CE orbit brings the secondary into contact earlier on the RGB, when its helium core is smaller. The final period thus depends on both episodes of mass transfer.

\section{Discussion}
\label{sec:discussion}

\subsection{Metallicity of the progenitors}\label{sec:metal}

Models 1--4 have $Z=0.002$ or 0.00325, and the refined grid adds 19 solutions at $Z=0.00825$--0.00950, occupying five of its 17 metallicities; the first grid alone would have placed all solutions at $Z\le0.00325$. The larger number of refined-grid solutions reflects the denser sampling of that region and does not favour it over lower metallicities. Model~11 has the highest metallicity and the lightest WD ($0.385\ms$).

Extending the primary mass to $60\ms$ produced 3529 bound BH + He WD binaries, none of which satisfied the BH mass cut: the maximum BH masses at $Z=0.014$, 0.020, and 0.030 were 7.49, 7.03, and $7.19\ms$. These limits depend on the prescriptions for wind mass loss, remnant formation, and binary interactions, as well as on the range of initial orbits, and do not establish an upper metallicity limit for \g. A detailed exploration of alternative wind and remnant prescriptions \citep[e.g.][]{belczynski2010,bjorklund2021} is beyond the scope of this Letter.

The WD mass provides an independent constraint. At the observed period, the core-mass--period relation gives $\mwd\simeq0.35$--$0.36\ms$ for $Z=0.02$ and 0.39--$0.41\ms$ for $Z=0.001$ \citep{tauris1999,mou2025}, and our models follow it at their metallicity (Fig.~\ref{fig:grid}). A comparison with the $Z=0.001$ He WD sequences of \citet{serenelli02} shows that the WD mass inferred from the observed radius and effective temperature is largely insensitive to the progenitor metallicity. The value of \citet{elbadry2026}, $\mwd=0.35\pm0.02\ms$, therefore favours a near-solar-metallicity donor, whereas our prescriptions produce a $\sim$$10\ms$ BH only at $Z\lesssim0.01$. Either the WD mass lies near the upper end of current estimates, or the BH formed from a metal-rich progenitor with weaker wind mass loss than assumed here.

\subsection{Age and Galactic population}

The total age of \g\ is the WD formation time in our models plus its cooling age. At the observed $T_{\rm eff}$, residual H burning still contributes appreciably to the luminosity of He WDs in this mass range, and the remaining H content depends on the occurrence and strength of earlier H-shell flashes and on mass loss during them. Moderate differences in H content barely change the radius but substantially change the cooling time \citep{althaus25}, which ranges from $\simeq$1.1~Gyr for thick H envelopes \citep{althaus2013,elbadry2026} to $\simeq$0.8~Gyr when residual burning is negligible; the cooling computed by \texttt{MRBIN} for Model~11, 0.81~Gyr at $T_{\rm eff}\simeq8636$~K, lies at this lower bound. The resulting total ages are 5.6--13.7~Gyr (Table~\ref{tab:grid}); for Models 1, 8, and 11 they exceed our 13~Gyr integration limit, and they remain approximate because the cooling ages correspond to WDs less massive than those predicted here. The ages are set by the secondary: in Model~1 the BH forms after 8.4~Myr, but the companion fills its Roche lobe only after another 12.55~Gyr. Models 11 and 14, with $0.925$ and $1.075\ms$ secondaries, form WDs more than 5~Gyr apart, although differences in metallicity and initial orbit also contribute.

Ten models have ages within the 9.2~Gyr thin-disc history adopted by \citet{santos}, some older models have metallicities near the thick-disc mean of $Z=0.010$ in that study, and Model~1 combines a low metallicity with an old age, as expected for a halo progenitor. These ranges overlap across populations. The tangential velocity of \g\ ($\varv_{\rm tan}\simeq53$~km\,s$^{-1}$) is consistent with the thin disc, although a thick-disc origin cannot be excluded; a systemic radial velocity would provide a stronger kinematic test.

\subsection{Alternative histories}

Birth in an open cluster is compatible with subsequent isolated evolution if encounters leave the binary largely undisturbed. An exchange encounter could instead pair the BH with a low-mass star \citep{dicarlo}. \g\ is not included in the cluster analysis of \citet{marin}, and we have no evidence linking it to a particular cluster.

In a hierarchical triple, two massive inner stars could merge before core collapse, leaving the low-mass tertiary to become the donor, as in the inner-merger scenario proposed for \textit{Gaia} BH1 \citep{li}. Such a scenario would have to preserve the outer orbit and allow the tertiary to fill its Roche lobe. The rapid formation of the BH alone does not require a merger. A different triple history has been proposed for \textit{Gaia} BH27, whose massive, magnetic WD probably formed through the merger of an inner WD pair orbiting the BH \citep{elbadry2026}; the low-mass He WD in \g\ instead points to envelope stripping by the BH.

The initial mass ratios of the 23 models, $q_{\rm i}=M_{2,\rm i}/M_{1,\rm i}$, span just 0.033--0.044. Our grids were designed to identify possible progenitors of \g\ and assess whether isolated binary evolution can reproduce its observed properties. Estimating how frequently such systems form would require a population synthesis study accounting for the initial mass function and the distributions of binary parameters \citep{moe}, which is beyond the scope of this work.

\section{Conclusions}

We identified 23 isolated binary evolution models that reproduce both component masses and the orbital period of \g\ within the adopted observational uncertainties. In all of them, a CE phase leaves the BH with a main-sequence companion in an orbit of a few weeks, which stable mass transfer from the red giant later widens to the observed period of nearly six months. The predicted circular orbits are consistent with the measured eccentricity at the $1.5\sigma$ level. \g\ lies on the core-mass--period relation of stripped red giants, which depends on metallicity, so the WD mass acts as an indicator of the progenitor metallicity. The measured $\mwd\simeq0.35\ms$ \citep{elbadry2026} favours a near-solar-metallicity donor, whereas our prescriptions produce a $\sim$$10\ms$ BH only at $Z\lesssim0.01$, yielding $\mwd=0.385$--$0.399\ms$. Part of this difference arises because our models follow low-metallicity relations at all $Z$; detailed relations at the metallicity of our solutions give 0.36--$0.375\ms$. Either the WD mass lies near the upper end of current estimates, or the BH formed from a metal-rich progenitor with weaker wind mass loss than assumed here. A more precise WD mass would therefore constrain both the formation channel and the winds of the BH progenitor. The total ages, 5.6--13.7~Gyr, leave the Galactic origin of \g\ open. Our models thus show that \g\ can be reproduced through isolated binary evolution following a well-defined evolutionary pathway.

\begin{acknowledgements}

This work was partially supported by the Spanish MINECO grant PID2023-148661NB-I00, the AGAUR/Generalitat de Catalunya grant SGR-386/2021, the MINECO grant PID2020-117252GB-I00 and the PhD grant PRE2021-100503 funded by MICIU/AEI/10.13039/501100011033 and ESF+. RR acknowledges support from Grant RYC2021-030837-I, funded by MCIN/AEI/10.13039/501100011033 and by “European Union NextGeneration EU/PRTR”. 
This work has made use of data from the European Space Agency (ESA) mission {\it Gaia} (\url{https://www.cosmos.esa.int/gaia}), processed by the {\it Gaia} Data Processing and Analysis Consortium (DPAC, \url{https://www.cosmos.esa.int/web/gaia/dpac/consortium}). Funding for the DPAC has been provided by national institutions, in particular the institutions participating in the {\it Gaia} Multilateral Agreement.
Generative AI tools (OpenAI ChatGPT and Anthropic Claude) were used for drafting and language editing of this manuscript. All authors reviewed the final text and take full responsibility for its content.
\end{acknowledgements}
\section*{Data Availability Statement}
The data underlying this article are available in the article.  Supplementary material will be shared on reasonable request to the corresponding author.

\bibliographystyle{aa}
\bibliography{BH21}

\begin{appendix}

\nolinenumbers
\onecolumn
\section{Models reproducing \g}

\begin{table*}[h!]
\caption{Progenitors and final properties of the 23 \texttt{MRBIN} models satisfying the two mass cuts and the orbital period cut.}
\label{tab:grid}
\centering
\normalsize
\renewcommand{\arraystretch}{1.13}
\begin{tabular*}{\textwidth}{@{\extracolsep{\fill}}lrrrrrrrrrr@{}}
\toprule
 &\multicolumn{5}{c}{Initial binary}&\multicolumn{3}{c}{Final BH + He WD binary}&\multicolumn{2}{c}{Age}\\
\cmidrule(lr){2-6}\cmidrule(lr){7-9}\cmidrule(l){10-11}
 & $M_{1,\rm i}$ ($M_\odot$) & $M_{2,\rm i}$ ($M_\odot$) & $P_{\rm i}$ (d) & $e_{\rm i}$ & $10^{3}Z$ & $\mbh$ ($M_\odot$) & $\mwd$ ($M_\odot$) & $P$ (d) & $t_{\rm WD}$ (Gyr) & $t_{\rm sys}$ (Gyr)\\
\midrule
Model 1 & 26.00 & 0.850 & 7231.24 & 0.4 & 2.00 & 10.191 & 0.3931 & 172.744 & 12.59 & 13.69 \\
Model 2 & 26.00 & 1.150 & 11896.69 & 0.8 & 3.25 & 10.171 & 0.3987 & 172.743 & 4.83 & 5.93 \\
Model 3 & 26.25 & 1.000 & 8115.06 & 0.6 & 3.25 & 10.360 & 0.3979 & 172.697 & 7.71 & 8.81 \\
Model 4 & 26.25 & 1.150 & 3414.55 & 0.4 & 3.25 & 10.514 & 0.3988 & 172.777 & 4.78 & 5.88 \\
Model 5 & 26.40 & 0.950 & 1487.09 & 0.2 & 8.50 & 9.560 & 0.3938 & 172.875 & 10.94 & 12.04 \\
Model 6 & 26.40 & 1.000 & 1752.62 & 0.2 & 8.25 & 9.640 & 0.3972 & 172.807 & 9.10 & 10.20 \\
Model 7 & 26.40 & 1.000 & 3028.14 & 0.6 & 9.00 & 9.549 & 0.3872 & 172.710 & 9.27 & 10.37 \\
Model 8 & 26.50 & 0.925 & 1478.01 & 0.0 & 9.00 & 9.605 & 0.3873 & 172.896 & 12.13 & 13.23 \\
Model 9 & 26.50 & 0.975 & 3568.85 & 0.6 & 8.75 & 9.679 & 0.3905 & 172.737 & 10.20 & 11.30 \\
Model 10 & 26.50 & 1.000 & 3028.14 & 0.6 & 9.00 & 9.678 & 0.3873 & 172.873 & 9.26 & 10.36 \\
Model 11 & 26.60 & 0.925 & 1487.09 & 0.2 & 9.50 & 9.673 & 0.3854 & 172.664 & 12.19 & 13.29 \\
Model 12 & 26.70 & 1.075 & 3287.40 & 0.6 & 8.25 & 10.108 & 0.3972 & 172.730 & 7.13 & 8.23 \\
Model 13 & 26.90 & 1.075 & 1942.64 & 0.4 & 8.25 & 10.379 & 0.3973 & 172.895 & 7.02 & 8.12 \\
Model 14 & 26.90 & 1.075 & 3028.14 & 0.6 & 8.50 & 10.344 & 0.3939 & 172.849 & 7.12 & 8.22 \\
Model 15 & 27.10 & 1.025 & 2289.52 & 0.4 & 8.25 & 10.596 & 0.3972 & 172.817 & 8.34 & 9.44 \\
Model 16 & 27.10 & 1.050 & 1648.31 & 0.4 & 8.75 & 10.563 & 0.3905 & 172.686 & 7.54 & 8.64 \\
Model 17 & 27.20 & 1.125 & 1789.43 & 0.4 & 8.25 & 10.840 & 0.3980 & 172.794 & 5.95 & 7.05 \\
Model 18 & 27.30 & 0.975 & 1614.41 & 0.2 & 8.50 & 10.787 & 0.3939 & 172.807 & 9.89 & 10.99 \\
Model 19 & 27.30 & 1.000 & 1487.09 & 0.2 & 8.75 & 10.782 & 0.3906 & 172.771 & 8.99 & 10.09 \\
Model 20 & 27.40 & 1.050 & 2108.96 & 0.4 & 8.25 & 10.980 & 0.3973 & 172.831 & 7.62 & 8.72 \\
Model 21 & 27.40 & 1.100 & 3028.14 & 0.6 & 8.25 & 11.030 & 0.3972 & 172.671 & 6.54 & 7.64 \\
Model 22 & 27.50 & 0.975 & 3287.40 & 0.6 & 8.25 & 10.943 & 0.3973 & 172.846 & 10.04 & 11.14 \\
Model 23 & 27.70 & 0.975 & 1478.01 & 0.0 & 8.50 & 11.030 & 0.3940 & 172.843 & 9.83 & 10.93 \\
\bottomrule
\end{tabular*}
\tablefoot{Masses are in solar units and periods in days. Models 1--4 come from the first grid and Models 5--23 from the refined grid. We derived the WD formation time $t_{\rm WD}$ by subtracting the \texttt{MRBIN} cooling time from 13~Gyr. The illustrative age $t_{\rm sys}=t_{\rm WD}+1.1$~Gyr assumes the cooling time inferred by \citet{elbadry2026} for a $0.35\ms$ WD.}
\end{table*}

\twocolumn

\section{Numerical methods}

\subsection{Grids of initial binaries}
\label{app:grids}

The first grid contained 423\,360 binaries with $M_{1,\rm i}=24$--$29\ms$ and $M_{2,\rm i}=0.85$--$1.30\ms$ in steps of 0.25 and $0.05\ms$, respectively, at $Z=0.002$, 0.0025, 0.00275, 0.003, 0.00325, 0.0035, 0.004, 0.005, 0.006, 0.008, 0.010, 0.014, 0.02, and 0.03. Since it yielded solutions only at subsolar metallicities, a second grid extended the primary mass to $60\ms$ at the five highest metallicities (892\,800 binaries), to test whether more massive progenitors could produce BHs of the required mass despite stronger winds. A third grid (1\,304\,784 binaries), centred on the near-solutions found by the first grid at $Z=0.008$ and 0.010, spans $Z=0.008$--0.012 in steps of 0.00025, with mass steps of $0.1\ms$ for star~1 and $0.025\ms$ for star~2. After removing 18\,144 combinations shared by the first and third grids, the sample comprises 2\,602\,800 distinct initial binaries.

All grids use $e_{\rm i}=0$, 0.2, 0.4, 0.6, 0.8, and 0.9. For each eccentricity, we sampled 24 approximately logarithmically spaced values of $P_{\rm i}(1-e_{\rm i})^{3/2}$ between 650 and 4300~d, including selected values that yielded promising results in preliminary simulations. At fixed total mass, this quantity sets the periastron distance.

\subsection{Binary interaction prescriptions}
\label{app:setup}
For red giant and asymptotic giant branch donors, mass transfer is dynamically unstable when the donor-to-accretor mass ratio exceeds $q_{\rm crit}=0.362+[3(1-M_{\rm c}/M_{\rm d})]^{-1}$, where $M_{\rm c}$ and $M_{\rm d}$ are the core and total donor masses \citep{hjellming1987}. In a CE, the envelope is ejected when its binding energy equals a fraction $\ac$ of the orbital energy released:
\begin{equation}
 E_{\rm bind} =
 \frac{G M_1(M_1-M_{\rm c,1})}{\lambda_{\rm CE} R_1}
 = \ac\left(\frac{G M_{\rm c,1}M_2}{2a_{\rm f}}-
 \frac{G M_1M_2}{2a_{\rm i}}\right),
\end{equation}
where $M_1$, $M_{\rm c,1}$, and $R_1$ are the donor mass, core mass, and radius at the onset of the CE, $M_2$ is the companion mass, and $a_{\rm i}$ and $a_{\rm f}$ are the semimajor axes before and after the CE. The binding parameter $\lambda_{\rm CE}$ is computed from analytical fits to detailed stellar models that account for the evolutionary stage and structure of the donor \citep{claeys}, with a weighting factor of 0.5 between the prescriptions with and without ionisation energy. During stable mass transfer, material in excess of the Eddington rate leaves the system carrying the specific orbital angular momentum of the BH. A non-zero natal kick could significantly alter the post-collapse orbit or even disrupt the binary, depending on its magnitude and direction \citep{brandt1995,atri19}.

\section{Distribution of progenitors in the initial-mass plane}

\begin{figure}[!h]
\centering
\includegraphics[width=0.9\columnwidth]{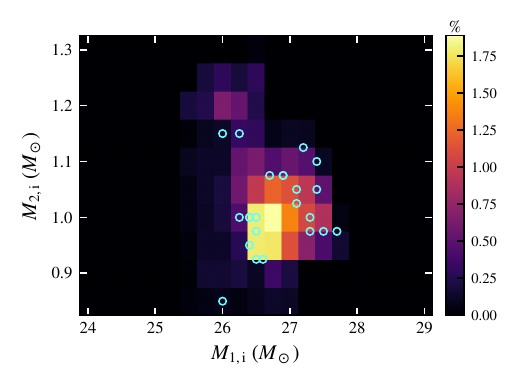}
\caption{Fraction of simulated binaries in each initial-mass bin ($0.25\ms$ by $0.05\ms$) that satisfy the criteria described in the text. Circles mark the 23 models of Table~\ref{tab:grid}.}
\label{fig:density}
\end{figure}

Figure~\ref{fig:density} shows how the 3789 systems satisfying both mass cuts, $150\le P\le200$\,d, and $e\le0.08$ populate the initial-mass plane. The fraction of simulated binaries per bin that meet these criteria peaks at 1.89\% at $(26.75,1.00)\ms$. This fraction depends on the metallicities and orbits sampled in each bin, which differ between grids. Since the grids were not weighted by the initial mass function or the distributions of binary parameters, these fractions cannot be interpreted as astrophysical occurrence rates.

\section{Evolutionary history of Model~1}

\begin{figure}[!ht]
\centering
\includegraphics[width=0.9\columnwidth]{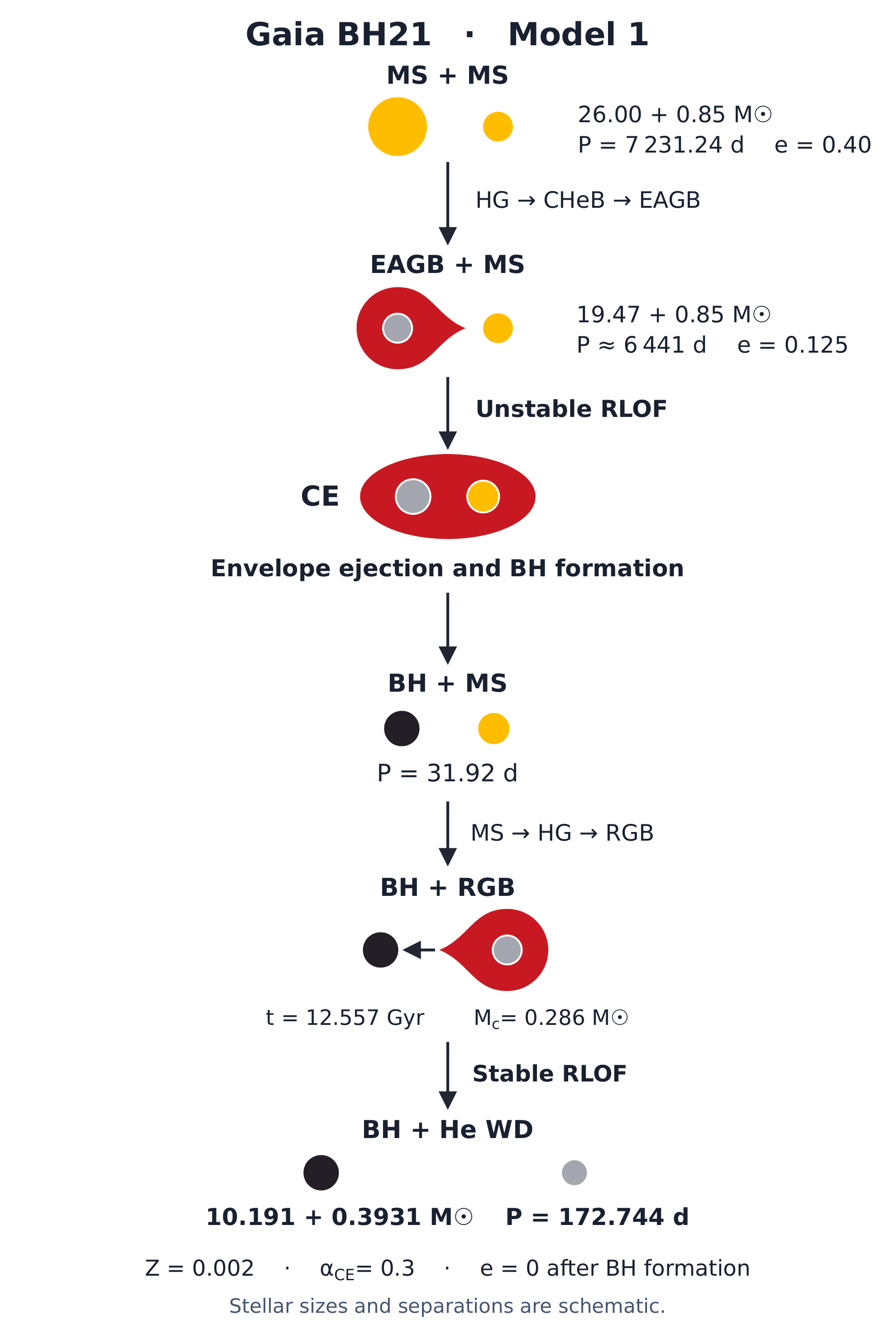}
\caption{Schematic evolution of Model~1 (Table~\ref{tab:grid}) illustrating the formation channel shared by all 23 solutions. The primary fills its Roche lobe on the EAGB, triggering a CE phase. The secondary subsequently transfers mass stably to the BH. MS, HG, CHeB, and RLOF denote the main sequence, Hertzsprung gap, core helium burning, and Roche-lobe overflow, respectively.}
\label{fig:evolution}
\end{figure}

\begin{figure}[!h]
\centering
\includegraphics[width=0.7\columnwidth]{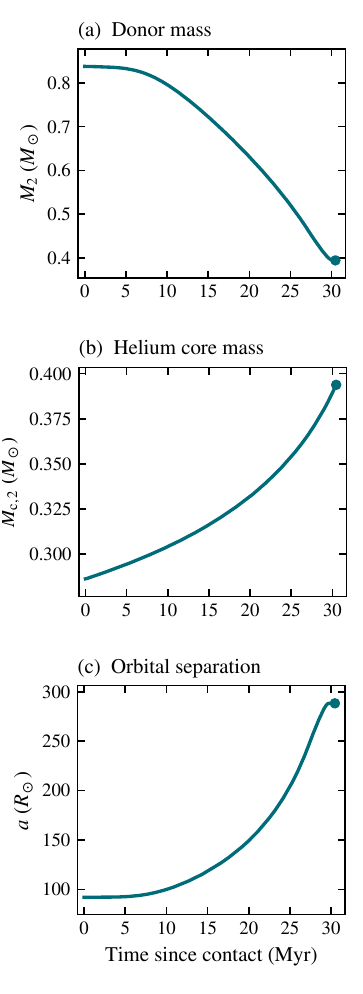}
\caption{Stable mass transfer from the red giant to the BH in the individual evolutionary track for the initial conditions of Model 1. Time is measured from the onset of Roche-lobe overflow at 12.557~Gyr. The donor loses most of its envelope (a) while its helium core grows (b) and the binary widens (c). Filled circles mark the first time step at which the secondary is classified as a He WD.}
\label{fig:transfer}
\end{figure}

Figure~\ref{fig:evolution} illustrates the evolutionary pathway of Model~1, which is common to all 23 solutions. Figure~\ref{fig:transfer} provides a more detailed view of the second mass-transfer episode, showing the evolution of the donor and the orbital separation.

\end{appendix}

\end{document}